\documentclass[11pt,a4paper]{article}
\usepackage[T1]{fontenc}
\usepackage{lmodern,amsmath,amssymb,amsthm,graphicx,booktabs,microtype,enumitem,longtable}
\usepackage[margin=2.5cm]{geometry}
\usepackage[font=small,labelfont=bf]{caption}
\usepackage[hidelinks]{hyperref}
\newcommand{\Dg}{\Delta\gamma}\newcommand{\geff}{\gamma_{\rm eff}}\newcommand{\Es}{E^*}\newcommand{\kL}{\hat k_L}
\newcommand{\p}{\partial}\newcommand{\N}{\mathcal N}\newcommand{\Uel}{U_{\rm el}}
\setlist{itemsep=2pt,topsep=3pt}
\begin{document}
\begin{center}
{\Large\bfseries Adhesion of rough surfaces and Burgers' equation:\\[3pt] exact results, bounds and the loss of stickiness}\\[9pt]
Michele Ciavarella\\[3pt]
{\small Department of Mechanics, Mathematics and Management, Politecnico di Bari, 70125 Bari, Italy}
\end{center}

\begin{abstract}\noindent
Joe, Thouless and Barber predict the adhesion of randomly rough elastic solids by adding the roughness from fine to coarse scales, each step giving a homogenised traction--gap law. The resulting partial differential equation has so far been solved numerically, and only when the interface is stable at the finest scale. We show that a change of variable, which adds to the gap the elastic displacement at the current scale, transforms it exactly into the viscous Burgers equation. The elastic compliance plays the role of time and the roughness spectrum that of viscosity. Elastic instabilities become shocks that satisfy the Maxwell equal-area rule, so the theory extends to adhesion of short range. For a Hurst exponent $H=1/2$ the viscosity is constant and the Cole--Hopf transformation gives the traction law, the contact area, the effective work of adhesion and the pull-off traction in closed form, with and without adhesion. For any spectrum we prove that (i) the effective work of adhesion is not smaller than the work of adhesion minus the elastic energy of full contact, (ii) it never vanishes, so there is no sharp threshold of stickiness, and (iii) the pull-off traction has an upper bound of Griffith type. The contact area and the adhesion decay together, apart from a logarithm. For other spectra the solution is a short sequence of Gaussian integrals. It reproduces published simulations for Hurst exponents from 0.1 to 0.8 and for the surface of the contact-mechanics challenge, and energy minimisation on rough surfaces confirms the results with adhesion. Persson's theory of 2002 violates bound (i) near its threshold. The crossover to negligible adhesion occurs when the elastic energy of full contact is close to the work of adhesion, in agreement with the criterion of Persson and Tosatti and, in order of magnitude, with the Bearing Area Model, whereas the criterion of Pastewka and Robbins is consistent with the theory in the range of their simulations but not for wider spectra.
\end{abstract}

\section*{Nomenclature}
\begin{small}
\begin{longtable}{@{}p{2.3cm}p{12.9cm}@{}}
$a(q)$ & elastic compliance at wavenumber $q$, $a=2/(\Es q)$; $a_1=a(q_1)$, $a_L=a(q_L)$\\
$A$ & contact fraction: probability that the interface is in contact\\
$b$ & inverse bandwidth, $b=q_L/q_1$\\
$C(q)$ & power spectral density of the isotropic roughness\\
$\Es$ & reduced (plane-strain) elastic modulus of the pair\\
$g,\ \bar g$ & gap; mean gap\\
$h,\ h',\ h''$ & root-mean-square (rms) height, slope and curvature of the roughness\\
$H$ & Hurst exponent, $C\propto q^{-2(H+1)}$\\
$\kL$ & dimensionless range of adhesion, $\kL=\Es\epsilon^2q_L/\Dg$; $\kL\to0$ is the zero-range limit\\
$m$ & $y/h$; $m_0=\sqrt{2a_1\Dg}/h$\\
$\N(\cdot)$ & cumulative distribution function of the standard normal variable\\
$\bar p$ & mean contact pressure, $\bar p=-\bar\sigma$\\
$q;\ q_L,\ q_1$ & wavenumber; its smallest (long wavelength) and largest (short wavelength) values\\
$T$ & roughness energy per unit area for $H=1/2$, $T=\Es q_Lh^2/[2(1-b)]$\\
$\Uel$ & elastic energy per unit area stored in full contact\\
$U_0(g)$ & interaction energy of flat surfaces, $U_0'=\sigma_0$, $U_0(\infty)=0$\\
$\Pi$ & parameter of Pastewka and Robbins, Eq.~(\ref{PR})\\
$X$ & dimensionless roughness, $X=\Es q_Lh^2/\Dg$\\
$y$ & transformed gap, $y=g+a\bar\sigma$\\
$\Dg,\ \geff$ & work of adhesion of flat surfaces; effective (macroscopic) work of adhesion\\
$\epsilon$ & equilibrium gap of the Lennard-Jones law, a measure of the range of adhesion\\
$\nu(a)$ & roughness ``viscosity'', $\nu=(\pi/2)\Es q^3C(q)$\\
$\sigma_0(g)$ & traction between flat surfaces, positive in tension\\
$\bar\sigma(g,q)$ & homogenised traction law including the roughness of wavenumbers above $q$\\
$\Sigma(y,a),\ \Phi(y,a)$ & traction as a function of $y$; its potential, $\Sigma=\p\Phi/\p y$, $\Phi(\infty)=0$\\
$\sigma_{\rm po}$ & pull-off traction, the maximum of $\bar\sigma$ at the coarsest scale
\end{longtable}
\end{small}

\section{Introduction}
The forces between atoms are strong enough to make any two solids stick, but most solids do not. The usual explanation is roughness. Fuller and Tabor (1975) showed that a small rms amplitude, of the order of a micrometre for soft rubber, is enough to destroy adhesion, and explained the result with a model of independent asperities. Real surfaces, however, are rough at many length scales, and the asperities on them have no definite size.

Persson and Tosatti (2001) avoided asperities with an energy argument. If the solids are in full contact, the work of adhesion $\Dg$ must pay for the elastic energy $\Uel$ of the deformation, and an effective value $\Dg-\Uel$ remains. Persson (2002) treated partial contact with a diffusion equation for the contact stress, in which the contact is lost where the tension reaches a Griffith value. The theory predicts a sharp loss of stickiness.

Other approaches focus on the threshold itself. Pastewka and Robbins (2014) derived from large simulations a criterion that contains the rms slope and curvature, and hence the finest scales. The Bearing Area Model, or BAM (Ciavarella, 2018), estimates the attraction from the geometry of the undeformed surface and gives a criterion that contains the rms height and the longest wavelength. Violano et al. (2021) reached a similar conclusion from the theory of Persson and Scaraggi (2014), and Ciavarella (2020) noted that these criteria are close to that of Persson and Tosatti. Which scales control stickiness is still debated.

Joe et al. (2017, 2018) followed a different route. They replaced the sharp distinction between contact and separation by a Lennard-Jones law, and followed the gap rather than the stress. The roughness is added from fine to coarse, and the mean traction law found at one scale becomes the interface law of the next. The method was written as a pair of partial differential equations by Joe et al. (2023) and interpreted as a stochastic process with a renormalisation of the traction law by Joe (2026). It agrees with simulations without adjustable factors, with and without adhesion. All its solutions are numerical. They also require that the interface be stable at the finest scale, which excludes soft solids and adhesion of short range, that is the conditions of the theories of the Johnson--Kendall--Roberts (JKR) type.

This paper shows that the equation of Joe and co-workers has an exact structure. In suitable variables it is the Burgers equation. Three consequences follow. The restriction to stable interfaces disappears. The case $H=1/2$ has a closed solution. General properties, such as the existence of a threshold, can be proved instead of computed. We then compare the results with energy minimisation on rough surfaces, with published simulations, and with the theories mentioned above.

\section{The multiscale theory}
A rigid surface with isotropic Gaussian roughness of spectrum $C(q)$, $q_L\le q\le q_1$, faces an elastic half-space of reduced modulus $\Es$. Its variance is
\begin{equation}
h^2=2\pi\int_{q_L}^{q_1}q\,C(q)\,dq .\label{h}
\end{equation}
Flat surfaces attract each other with a traction $\sigma_0(g)$ and
\begin{equation}
\Dg=\int_{g_0}^\infty\sigma_0\,dg,\qquad \sigma_0(g_0)=0 .
\end{equation}
For numerical examples we use the Lennard-Jones law
\begin{equation}
\sigma_0=\frac{8\Dg}{3\epsilon}\left[\Big(\frac{\epsilon}{g}\Big)^3-\Big(\frac{\epsilon}{g}\Big)^9\right],\qquad g_0=\epsilon .\label{LJ}
\end{equation}
Let $\bar\sigma(g,q)$ be the mean traction at mean gap $g$ when only the roughness of wavenumbers between $q$ and $q_1$ is present. Adding a thin band of roughness at $q$ perturbs the gap. The elastic response reduces or amplifies the perturbation by the factor $1+(2/\Es q)\,\p\bar\sigma/\p g$, and the average over the band gives (Joe et al., 2018, 2023)
\begin{equation}
\frac{\p\bar\sigma}{\p q}=-\frac{\pi q\,C(q)}{\left[1+\dfrac{2}{\Es q}\dfrac{\p\bar\sigma}{\p g}\right]^2}\,\frac{\p^2\bar\sigma}{\p g^2},\qquad \bar\sigma(g,q_1)=\sigma_0(g).\label{JB}
\end{equation}
The equation is solved from $q_1$ down to $q_L$. The effective work of adhesion is the work needed to separate the rough surfaces from their equilibrium at zero load,
\begin{equation}
\geff=\int_{\bar g_0}^\infty\bar\sigma(g,q_L)\,dg,\qquad \bar\sigma(\bar g_0,q_L)=0 .\label{geff}
\end{equation}
Equation~(\ref{JB}) requires the bracket to be positive. For the law (\ref{LJ}) at the finest scale this means $\Es\epsilon^2q_1/\Dg>2.5$.

\section{Transformation to Burgers' equation}\label{sec:B}
We measure the scale by the compliance $a=2/(\Es q)$, which grows as longer waves are added, and replace the gap by
\begin{equation}
y=g+a\,\bar\sigma .\label{y}
\end{equation}
The quantity $a\bar\sigma$ is the elastic displacement of a half-space loaded at wavenumber $q$ by a traction of amplitude $\bar\sigma$, so $y$ is the gap before this displacement. With $\Sigma(y,a)=\bar\sigma(g,q)$, Eq.~(\ref{JB}) becomes (Appendix~\ref{app:B})
\begin{equation}
\frac{\p\Sigma}{\p a}+\Sigma\,\frac{\p\Sigma}{\p y}=\nu(a)\,\frac{\p^2\Sigma}{\p y^2},\qquad \nu=\frac{\pi}{2}\,\Es q^3C(q).\label{Bu}
\end{equation}
This is the viscous Burgers equation, with a viscosity set by the spectrum. The strong nonlinearity of Eq.~(\ref{JB}) is reduced to simple advection. The total variance added between two scales is $\int2\nu\,da=h^2$. In terms of the potential,
\begin{equation}
\frac{\p\Phi}{\p a}+\frac12\Big(\frac{\p\Phi}{\p y}\Big)^2=\nu\,\frac{\p^2\Phi}{\p y^2},\qquad \Sigma=\frac{\p\Phi}{\p y},\qquad \geff=-\min_y\Phi(y,a_L).\label{HJ}
\end{equation}
The last relation holds because $\Sigma=0$ at the minimum, where $y=g$. The pull-off traction is $\sigma_{\rm po}=\max\Sigma(y,a_L)$. Any property that averages like the traction, such as the contact fraction $A$, obeys the linear equation
\begin{equation}
\frac{\p A}{\p a}+\Sigma\,\frac{\p A}{\p y}=\nu\,\frac{\p^2A}{\p y^2}.\label{A}
\end{equation}
Only the function $a(q)$ contains the elasticity of the solid. The transformation is unchanged for other linear systems, for example the elastic layer of Joe (2026), if $a$ increases as $q$ decreases.

\begin{figure}[t]\centering\includegraphics[width=.97\textwidth]{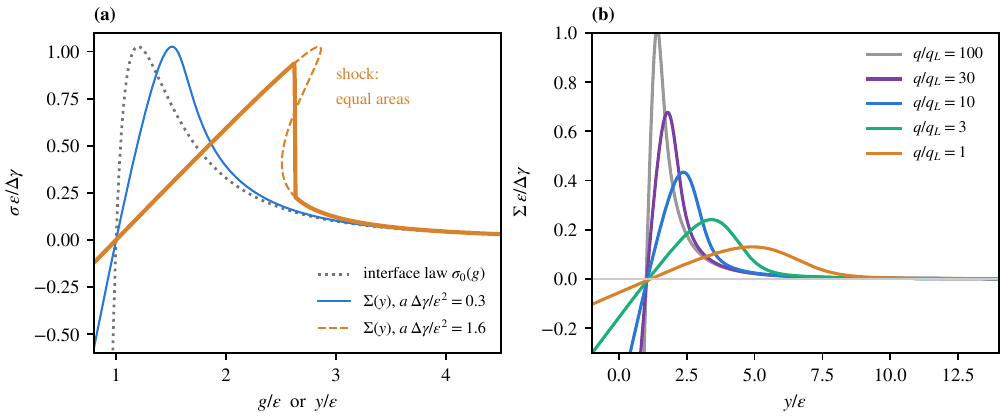}
\caption{(a) The change of variable shears the interface law. If the compliance is large the sheared law (dashed) is multivalued and the solution jumps (solid) so that equal areas are cut off. (b) Traction $\Sigma$ as longer waves are added; $H=1/2$, $q_1/q_L=100$, $\kL=0.1$, $X=0.4$.}\label{f1}\end{figure}

The solution must start from the finest scale. Above $q_1$ there is no roughness and $\nu=0$. Starting from $a=0$, where $y=g$, the inviscid equation carries $\sigma_0$ to $a_1=a(q_1)$. Its solution is
\begin{equation}
\Phi(y,a_1)=\min_g\left[U_0(g)+\frac{(y-g)^2}{2a_1}\right].\label{HL}
\end{equation}
This is the minimum of interface energy plus elastic energy at the scale $q_1$. When $a_1$ is small, $\Sigma(y,a_1)$ is the law $\sigma_0$ sheared by Eq.~(\ref{y}). When $a_1$ is large, the sheared law is multivalued (Fig.~\ref{f1}a). This is the elastic instability at which Eq.~(\ref{JB}) fails. The minimum in Eq.~(\ref{HL}) selects the lowest energy and replaces the multivalued part by a jump that cuts off equal areas. In the language of Burgers' equation the jump is a shock, and in thermodynamics it is the Maxwell construction. The theory therefore describes equilibrium states, free from hysteresis, for any range of adhesion. As longer waves are added the shock spreads and the law becomes lower and wider (Fig.~\ref{f1}b).

In the zero-range limit $U_0=-\Dg$ at $g=0$, $U_0=0$ for $g>0$, and $g<0$ is forbidden. Then
\begin{equation}
\Phi(y,a_1)=\begin{cases} y^2/(2a_1)-\Dg, & y<y_0\quad\text{(contact)}\\ 0, & y>y_0\quad\text{(separation)}\end{cases},\qquad y_0=\sqrt{2a_1\Dg}.\label{ZR}
\end{equation}

\section{General results}\label{sec:gen}
Three properties hold for any spectrum with finite $h$. They are proved in Appendix~\ref{app:P}.

The first is a lower bound for the effective adhesion,
\begin{equation}
\geff\ \ge\ \Dg-\Uel,\qquad \Uel=\frac{\pi}{2}\Es\int_{q_L}^{q_1}q^2C(q)\,dq ,\label{bound}
\end{equation}
where $\Uel$ is the elastic energy of full contact. The bound is also true outside the present theory. Full contact is one of the states available to the system, its energy is $\Uel-\Dg$, and the equilibrium energy $-\geff$ cannot be higher. It is a necessary condition for any theory of equilibrium adhesion at small slopes.

The second property is that there is no threshold. For adhesion of zero range, $\geff>0$ for every finite value of $h$ and $\Es$, so the solids never lose adhesion completely in this theory. A Gaussian surface always has some points high enough to touch, and at large separation the adhesion of these points prevails over their repulsion. An interaction with an attractive tail makes the property evident, since distant surfaces attract each other. What disappears is measurable adhesion, as discussed below.

The third property concerns pull-off. If the traction is attractive at all separations larger than that of its maximum, the maximum satisfies
\begin{equation}
\sigma_{\rm po}\ \le\ \sqrt{\Es q_L\,\geff}.\label{po}
\end{equation}
This has the form of the Griffith condition that Persson (2002) assumed for detachment at each scale, $\sigma_a^2=c_G\Es q\,\geff(q)$ with $c_G=1/2$. The present theory gives $c_G=1$, as an upper bound rather than as an equality.

\section{Closed solution for $H=1/2$}\label{sec:half}
If $C\propto q^{-3}$, that is $H=1/2$, the viscosity is constant and $2\nu=T$, with
\begin{equation}
T=\frac{h^2}{a_L-a_1}=\frac{\Es q_Lh^2}{2(1-b)},\qquad b=\frac{q_L}{q_1}.\label{T}
\end{equation}
The transformation of Hopf (1950) and Cole (1951), $\Phi=-T\ln Z$, turns Eq.~(\ref{HJ}) into the heat equation, and
\begin{equation}
Z(y)=e^{-\Phi(y,a_L)/T}=\frac{1}{h\sqrt{2\pi}}\int_{-\infty}^\infty\exp\left[-\frac{\Phi(y',a_1)}{T}-\frac{(y-y')^2}{2h^2}\right]dy' .\label{CH}
\end{equation}
The complete problem is reduced to one integral, for any interface law. The formula has the structure of a partition function in which $T$, the energy scale of the roughness, takes the place of temperature.

For other values of $H$ the viscosity changes with the scale and we have found no single closed formula. The solution is still simple to obtain. If the spectrum is divided into bands and $\nu$ is taken constant in each, Eq.~(\ref{CH}) is exact band by band, and the complete solution is a short sequence of Gaussian integrals. This is the method used below for $H\ne1/2$. The opposite limit is also elementary. When all the roughness is concentrated at one wavenumber, $\Phi(y,a_L)$ is the Gaussian average, with variance $h^2$, of the potential (\ref{HL}) evaluated at $a_1=a_L$.

For adhesion of zero range, Eq.~(\ref{ZR}), the integral is elementary. Writing $m=y/h$ and $m_0=y_0/h$, so that $m_0^2=2b\Dg/[(1-b)T]$,
\begin{equation}
Z=\underbrace{\N(m-m_0)}_{\text{separated}}+\underbrace{\sqrt b\;e^{\Dg/T-(1-b)m^2/2}\;\N\!\left(\frac{m_0-bm}{\sqrt b}\right)}_{\text{in contact},\ Z_c}\label{Z}
\end{equation}
and
\begin{equation}
\geff=T\,\max_m\ln Z(m),\qquad A=\frac{Z_c}{Z},\qquad \bar\sigma=-\frac{T}{h}\frac{d\ln Z}{dm},\qquad \bar g=hm-a_L\bar\sigma .\label{exact}
\end{equation}
These formulas give the effective adhesion, the contact fraction and the whole traction--gap law in terms of $\Dg/T$ and $b$. For $H=1/2$ the elastic energy of full contact is
\begin{equation}
\Uel=\tfrac12\,T\ln(q_1/q_L).
\end{equation}

When the spectrum is wide the result simplifies further. For $b\to0$ with $\Dg/T$ large enough, Eq.~(\ref{Z}) depends on one parameter,
\begin{equation}
Z\simeq\N(m)+B\,e^{-m^2/2},\qquad B=\sqrt b\;e^{\Dg/T}\,\N\!\left(\sqrt{2\Dg/T}\right)\simeq e^{(\Dg-\Uel)/T}.\label{BB}
\end{equation}
The maximum is at $m=1/(\sqrt{2\pi}B)$, so
\begin{equation}
\frac{\geff}{T}=\ln\left[\N\!\left(\frac{1}{\sqrt{2\pi}\,B}\right)+B\,e^{-1/(4\pi B^2)}\right].\label{simple}
\end{equation}
When $B\gg1$ the solids are sticky and $\geff\to T\ln B=\Dg-\Uel$, so the bound (\ref{bound}) becomes the exact result, which is that of Persson and Tosatti. When $B\ll1$ the adhesion decreases as $e^{-1/(4\pi B^2)}$. It is not zero, but it soon becomes negligible. The crossover between the two regimes is centred at $\Dg=\Uel$ and has a width of order $T$, that is $2\Uel/\ln(q_1/q_L)$. It becomes relatively sharper as the spectrum widens, but only logarithmically.

On the non-sticky side the contact fraction and the adhesion are related by
\begin{equation}
A\simeq2\,\frac{\geff}{T}\,\ln\frac1A .\label{log}
\end{equation}
Contact outlives adhesion only by a logarithmic factor.

The same formulas describe contact without adhesion. Setting $\Dg=0$ and $m_0=0$ in Eqs.~(\ref{Z}) and (\ref{exact}) gives the hard-contact law,
\begin{equation}
\bar p=\frac{T}{h}\frac{d}{dm}\ln\left[\N(m)+\sqrt b\,e^{-(1-b)m^2/2}\,\N(-\sqrt b\,m)\right],\qquad \bar g=hm+a_L\bar p .\label{hard}
\end{equation}
For light load and a wide spectrum, contact area and pressure are proportional,
\begin{equation}
A=\sqrt{2\pi}\;\frac{\bar p}{\Es h'} .\label{BGT}
\end{equation}
The coefficient 2.51 is that of the asperity theory of Bush, Gibson and Thomas (1975); Persson's theory (2001) gives $\sqrt{8/\pi}=1.60$. The limit is approached slowly. For other values of $H$ the numerical solution at $q_1/q_L=100$ gives 2.9 for $H=0.3$, 2.7 for $H=0.5$ and 2.4 for $H=0.8$, at $A\simeq0.015$--0.02. The simulations of Pastewka and Robbins (2014) give about 2, so the present theory overestimates the area at light load, although it predicts the load--gap relation well.

\section{Comparison with simulations}
\begin{figure}[t]\centering\includegraphics[width=\textwidth]{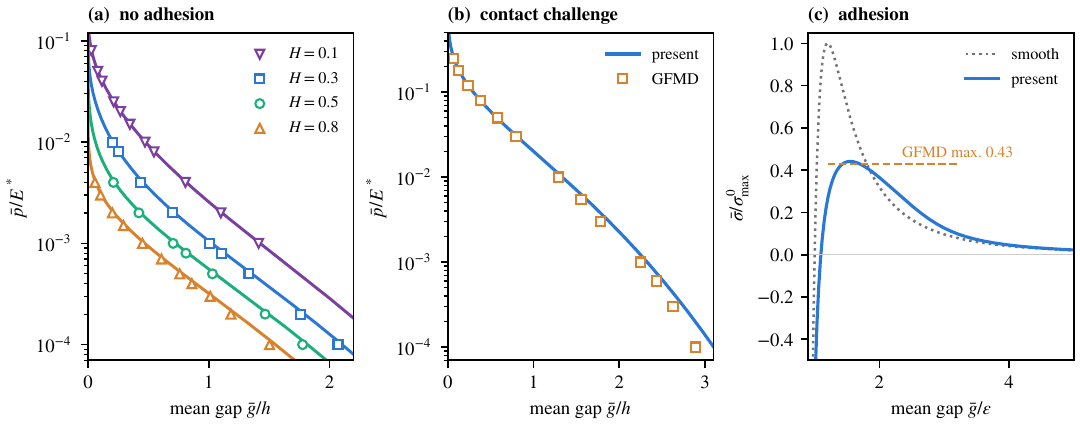}
\caption{Published GFMD results (symbols) and present theory (lines), without fitting. (a) Load--gap relation without adhesion for four Hurst exponents, $q_1/q_L=250$. (b) Surface of the contact-mechanics challenge. (c) Traction law with adhesion for the surface of Persson and Scaraggi (2014). The points in (a) and (b) were read from Joe et al. (2023).}\label{f2}\end{figure}

Published simulations allow a test without adjustable parameters, both of the closed formula and of the band-by-band solution (Fig.~\ref{f2}). Joe et al. (2023) report results of Green's function molecular dynamics (GFMD) without adhesion for four self-affine surfaces, with $H=0.1$, 0.3, 0.5 and 0.8, $q_1/q_L=250$ and $q_Lh=2.5\times10^{-3}$. We read the simulated points from their figure. For $H=0.5$ we use Eq.~(\ref{hard}), and for the other surfaces the sequence of Gaussian integrals. At a given mean gap the pressure exceeds the simulated value by 1--4\% for $H=0.1$, over two decades of load, and by 3--7\% for the other surfaces up to $\bar g\simeq h$ (Fig.~\ref{f2}a). The difference grows to about 10\% at the largest gaps, where few points of the numerical surface are in contact. The solution also agrees within 3\% with the finite-difference curves of Joe et al. (2023), as it should, since the equation is the same.

A more severe test is the surface of the contact-mechanics challenge (M\"user et al., 2017), which has $H=0.8$, a roll-off at $5q_L$, $q_1/q_L=10^3$ and $q_Lh=0.048$. The band-by-band solution is within 4\% of the simulations for $\bar g<0.8h$, that is for pressures between $0.03\Es$ and $0.25\Es$ (Fig.~\ref{f2}b). At larger gaps it is too high, by 10--26\% for $\bar g$ between $1.3h$ and $2.4h$ and by a factor of two at $2.9h$. Joe et al. (2023) found the same deviation and attributed it to the finite size of the simulated surface, whose highest point is limited, while a Gaussian distribution has no limit.

Few bands are needed. With ten bands the pressure differs from the converged solution by at most 2\% for these surfaces, and with twenty by 0.5\%. The calculation takes about one second.

The last case is the adhesive surface of Persson and Scaraggi (2014), with $H=0.8$, a roll-off at $4q_L$, $q_1/q_L=64$ and $h=0.52\,\epsilon$ (Fig.~\ref{f2}c). Equation~(\ref{Bu}) gives a maximum traction of 0.44 of the value for flat surfaces. GFMD gives 0.43, and the finite-difference solution of Joe et al. (2023) 0.44.

To test the effective adhesion we generated periodic Gaussian surfaces with $q_1/q_L=16$ and minimised the sum of elastic and Lennard-Jones energy over the gap field at zero load. Minus the minimum per unit area is $\geff$, so no pull-off has to be simulated. Details are in Appendix~\ref{app:N}. The results depend on $H$, $q_1/q_L$ and
\begin{equation}
X=\frac{\Es q_Lh^2}{\Dg},\qquad \kL=\frac{\Es\epsilon^2q_L}{\Dg}.
\end{equation}
\begin{figure}[t]\centering\includegraphics[width=\textwidth]{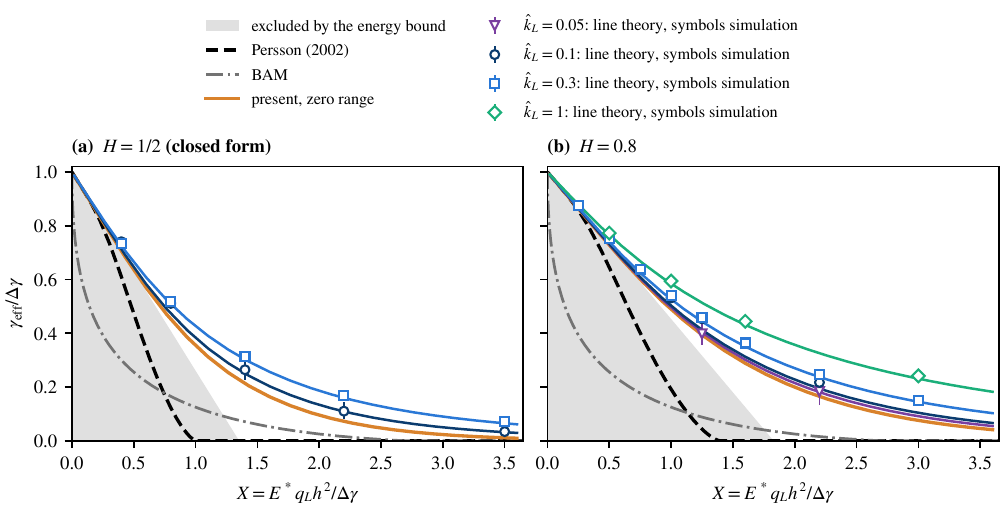}
\caption{Effective work of adhesion, $q_1/q_L=16$. Coloured lines: present theory with the Lennard-Jones law, from Eq.~(\ref{CH}) in (a) and from Eq.~(\ref{Bu}) in (b). Symbols: energy minimisation, with the range between surfaces.}\label{f3}\end{figure}
\begin{table}[t]\centering\small
\caption{Effective adhesion $\geff/\Dg$ for $H=1/2$, $q_1/q_L=16$; contact fraction in brackets. Theory: Eq.~(\ref{CH}) with the Lennard-Jones law, and Eq.~(\ref{exact}) for zero range. Simulations: mean of 3 ($\kL=0.1$) or 2 ($\kL=0.3$) surfaces.}\label{t1}
\begin{tabular}{lcccccc}\toprule
 & Bound & Zero range & \multicolumn{2}{c}{$\kL=0.1$} & \multicolumn{2}{c}{$\kL=0.3$}\\ \cmidrule(lr){4-5}\cmidrule(lr){6-7}
$X$ & (\ref{bound}) & theory & theory & simulation & theory & simulation\\ \midrule
0.4 & 0.704 & 0.706 (0.99) & 0.712 (0.98) & 0.740 (0.99) & 0.726 (0.95) & 0.733 (0.95)\\
0.8 & 0.409 & 0.452 (0.88) & 0.473 (0.84) & 0.511 (0.88) & 0.509 (0.76) & 0.519 (0.76)\\
1.4 & 0 & 0.213 (0.60) & 0.250 (0.56) & 0.264 (0.59) & 0.302 (0.49) & 0.315 (0.49)\\
2.2 & 0 & 0.072 (0.29) & 0.109 (0.29) & 0.110 (0.26) & 0.159 (0.27) & 0.169 (0.27)\\
3.5 & 0 & 0.011 (0.07) & 0.032 (0.09) & 0.034 (0.07) & 0.065 (0.10) & 0.070 (0.11)\\ \bottomrule
\end{tabular}\end{table}
Table~\ref{t1} and Fig.~\ref{f3} show the comparison. The theory is within $0.015\,\Dg$ of the mean simulated value for $\kL\ge0.3$, and within about $0.04\,\Dg$ for $\kL\le0.1$. In the second group the finest waves are unstable ($\kL q_1/q_L<2.5$), so the original form (\ref{JB}) cannot be used and the shock of Eq.~(\ref{HL}) is essential. The theory is there slightly below the simulations at moderate roughness. A Lennard-Jones interaction of longer range increases $\geff$ at large roughness, through the attraction between separated regions.

\section{Comparison with other theories}
At zero load and small slopes the $\geff$ of Persson's theory (2002) depends on $X$, $H$ and $q_1/q_L$ only. It agrees with the present theory for small roughness, where contact is nearly full. For larger roughness it falls below the bound (\ref{bound}), in the shaded region of Fig.~\ref{f3}. The violation does not depend on the simulations or on the range of adhesion. Table~\ref{t2} compares $X_c$, the roughness at which Persson's adhesion vanishes, with $X_b$, at which $\Uel=\Dg$. Equation~(\ref{bound}) requires $X_c\ge X_b$, whereas $X_c$ is smaller by 21--31\%.
\begin{table}[t]\centering\small
\caption{Threshold roughness $X$ in different theories. $X_{0.1}$ and $X_{0.01}$: present theory (zero range) at $\geff/\Dg=0.1$ and 0.01. For BAM, $X=2.69$ in all cases.}\label{t2}
\begin{tabular}{lccccccccc}\toprule
$H$ & \multicolumn{3}{c}{0.3} & \multicolumn{3}{c}{0.5} & \multicolumn{3}{c}{0.8}\\ \cmidrule(lr){2-4}\cmidrule(lr){5-7}\cmidrule(lr){8-10}
$q_1/q_L$ & 16 & $10^2$ & $10^4$ & 16 & $10^2$ & $10^4$ & 16 & $10^2$ & $10^4$\\ \midrule
$X_c$ (Persson, 2002) & 0.776 & 0.335 & 0.047 & 1.004 & 0.637 & 0.331 & 1.394 & 1.244 & 1.186\\
$X_b$ ($\Uel=\Dg$) & 1.064 & 0.471 & 0.068 & 1.353 & 0.860 & 0.434 & 1.829 & 1.600 & 1.506\\
$X_{0.1}$ & 1.58 & 0.58 & -- & 1.96 & 1.03 & 0.43 & 2.72 & 2.13 & --\\
$X_{0.01}$ & 2.89 & 0.94 & -- & 3.55 & 1.64 & 0.58 & 4.92 & 3.52 & --\\ \bottomrule
\end{tabular}\end{table}
The origin lies in the condition of detachment. In Persson's energy balance, detachment lowers the elastic energy but also gives up the adhesion of the area lost. With the assumed Griffith stress the second effect is larger, and the state reached has more energy than full contact.

\begin{figure}[t]\centering\includegraphics[width=.97\textwidth]{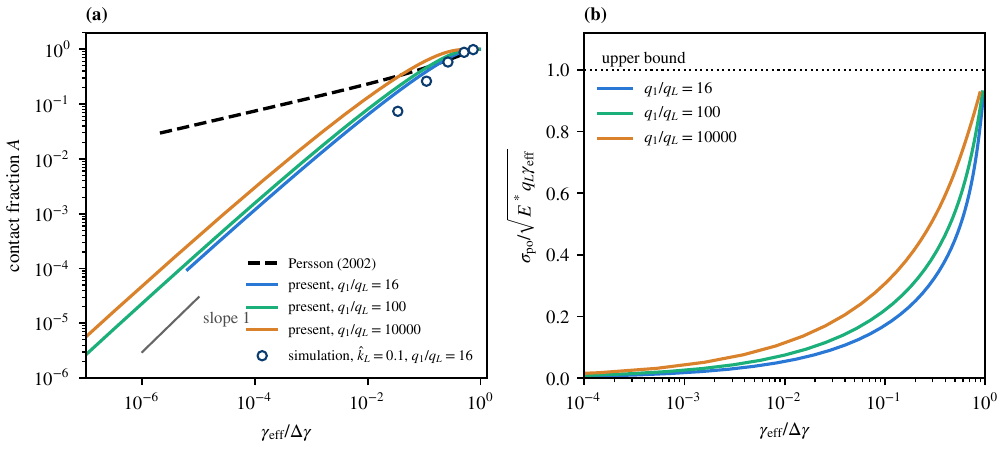}
\caption{$H=1/2$, zero range. (a) Contact fraction against effective adhesion. In the simulations contact is the area with gap below $1.2\,\epsilon$, and the tail of the attraction adds to $\geff$ at large roughness. (b) Pull-off traction divided by its upper bound.}\label{f4}\end{figure}

The two theories also differ near the loss of adhesion. In our numerical solution of Persson's equations the contact fraction decreases much more slowly than $\geff$, so a substantial contact would survive when adhesion is no longer measurable. Equation~(\ref{log}) gives instead proportionality with a logarithmic factor (Fig.~\ref{f4}a). At $\geff=10^{-3}\Dg$ the contact fraction is 1--2\% in the present theory and more than 10\% in Persson's.

\begin{figure}[t]\centering\includegraphics[width=.97\textwidth]{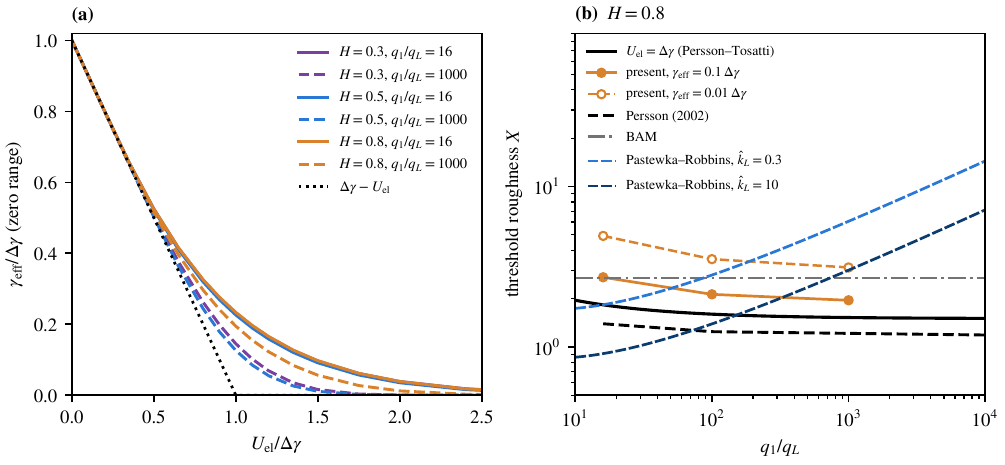}
\caption{(a) Effective adhesion against the elastic energy of full contact, zero range. (b) Threshold roughness for $H=0.8$ against bandwidth. For the present theory, which has no threshold, the roughness at $\geff=0.1\,\Dg$ and $0.01\,\Dg$ is shown.}\label{f5}\end{figure}

The energy argument of Persson and Tosatti (2001) performs better. When $\geff/\Dg$ is plotted against $\Uel/\Dg$, the curves for different $H$ nearly coincide at $q_1/q_L=16$, and remain close for wider spectra (Fig.~\ref{f5}a). At $\Uel=\Dg$ the adhesion that remains is 13--23\% of $\Dg$ and the contact fraction is close to 0.6. The condition $\Uel=\Dg$ of Persson and Tosatti is thus a good estimate of the crossover, although at that point the contact is partial and their formula predicts zero adhesion. For $H=0.8$ and a wide spectrum it reads $h<(0.24\,\lambda_L\Dg/\Es)^{1/2}$, with $\lambda_L=2\pi/q_L$ (Ciavarella, 2020). The experiments of Dalvi et al. (2019) on soft solids support this energy balance.

The Bearing Area Model leads to a similar conclusion by a different route. In the zero-range limit it gives, for a mean gap $\bar g=vh$ at zero load,
\begin{equation}
X=\varphi(v)\,e^{2v},\qquad \frac{\geff}{\Dg}=1-\N(v)-\tfrac12\varphi(v),\qquad \varphi(v)=\frac{e^{-v^2/2}}{\sqrt{2\pi}},\label{BAM}
\end{equation}
which vanishes at $v=1.57$, $X=2.69$. (An earlier fit gave 3.8; Ciavarella, 2020.) The scaling $h\propto(\Dg/\Es q_L)^{1/2}$ is that of the present theory for $H>1/2$, and the threshold falls between $X_{0.1}$ and $X_{0.01}$ for $H=0.8$. BAM is therefore a useful estimate of the roughness at which adhesion becomes negligible. However, it underestimates $\geff$ at small roughness, because it neglects the deformation due to adhesion, and it does not contain the dependence on bandwidth, which is important for $H\le1/2$.

The criterion of Pastewka and Robbins (2014) is written in terms of the finest scales,
\begin{equation}
\Pi=\frac{1}{\pi(3/16)^{2/3}}\;\frac{h'\,\Delta r\,\Es}{\kappa_{\rm rep}\,\Dg}\left(\frac{h'^2}{h''\,\Delta r}\right)^{2/3}<1,\label{PR}
\end{equation}
with $\kappa_{\rm rep}\simeq2$, $h''^2=\langle(\nabla^2h)^2\rangle$ and an attractive range $\Delta r=1.15\,\epsilon$ for the law (\ref{LJ}). It represented the outcome of all their simulations, in which a surface is sticky if the slope of the area--load curve, taken at 1\% contact, changes sign.

\begin{figure}[t]\centering\includegraphics[width=.97\textwidth]{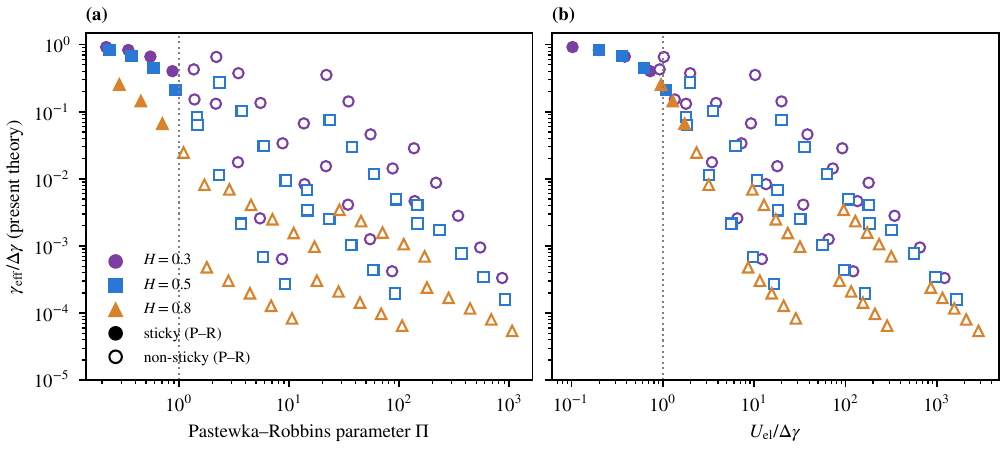}
\caption{Effective adhesion in the present theory for the 90 parameter combinations of Pastewka and Robbins (2014), against (a) their parameter $\Pi$ and (b) the elastic energy of full contact. Full symbols: sticky according to Eq.~(\ref{PR}).}\label{f6}\end{figure}

Their simulations used $H=0.3$, 0.5 and 0.8, $h'=0.1$ and 0.3, shortest wavelengths from 4 to 64 atomic spacings, longest wavelength 2048 spacings, and $\Dg/(\Es\epsilon)=5\times10^{-4}$, $5\times10^{-3}$ and $5\times10^{-2}$. We computed $\geff$ for these 90 combinations with Eq.~(\ref{Bu}), taking the spacing equal to $\epsilon$ (Fig.~\ref{f6}).
The 11 combinations with $\Pi<1$ all have measurable adhesion, $\geff\ge0.066\,\Dg$. Of the 79 with $\Pi>1$, 66 have a lower adhesion than this, and 54 less than $0.01\,\Dg$. The 13 exceptions have $H=0.3$ or 0.5, and in 10 of them $h\lesssim2\,\epsilon$, so the surfaces are within the range of attraction almost everywhere.

In the range of the simulations the two descriptions are therefore broadly consistent, although one contains $h'$ and $h''$ and the other is governed by $\Uel$. The same results are ordered somewhat better by $\Uel/\Dg$ (rank correlation $-0.78$) than by $\Pi$ ($-0.65$).

The difference appears outside that range (Fig.~\ref{f5}b). For $H>1/2$ Eq.~(\ref{PR}) predicts that stickiness improves without limit as finer roughness is added, $X\propto(q_1/q_L)^{0.4}$ for $H=0.8$. In the cases computed with the present theory finer roughness reduces $\geff$, which tends to a finite value. For $H=0.8$, $\kL=0.3$, the roughness allowed by Eq.~(\ref{PR}) leaves 13\% of $\Dg$ at $q_1/q_L=10^2$ but only 2\% at $10^3$. Ciavarella (2017) had noted that the criterion agrees with asperity theory for narrow spectra only. Ciavarella and Papangelo (2018) observed that the pull-off force in the simulations of Pastewka and Robbins seems to decay exponentially, without a clear threshold, as Sections~\ref{sec:gen} and \ref{sec:half} imply.

\section{Discussion}
The results show which scales control adhesion. The answer is contained in $\Uel\propto\int q^2C\,dq$. For $H>1/2$ the integral is dominated by the long waves, and adhesion depends on the rms height and the longest wavelength. For $H<1/2$ it is dominated by the short waves. $H=1/2$ is the boundary, where every decade contributes equally. Since most measured surfaces have $H$ near 0.8, the first case is the common one. With $H=0.8$, $\Dg=0.05$~J/m$^2$ and $\lambda_L=100\,\mu$m, the crossover $X\simeq1.5$ corresponds to $h\simeq1\,\mu$m for $\Es=1$~MPa and to $h\simeq35$~nm for $\Es=1$~GPa. The first value has the order of magnitude found by Fuller and Tabor on rubber.

The same estimate can be read as a limit on the modulus, and compared with the empirical criterion of Dahlquist (1969). According to this criterion an adhesive shows tack only if its elastic modulus is lower than about 0.3~MPa, whatever the adherend. The present theory gives $\Es\lesssim1.5\,\Dg/(q_Lh^2)$ for $H=0.8$ and a wide spectrum. A modulus of 0.3~MPa in an incompressible solid, $\Es=0.4$~MPa, corresponds with the values above to $h\simeq1.7\,\mu$m for $\lambda_L=100\,\mu$m and to $h\simeq5.5\,\mu$m for $\lambda_L=1$~mm. These are ordinary values for engineering and everyday surfaces. Dahlquist's modulus is therefore about what is needed to stick to common surfaces, whose work of adhesion and roughness vary within limited ranges. This may be why it appears to be a property of the adhesive alone. In the theory it is not universal. The limiting modulus decreases as $1/h^2$, so much stiffer solids can stick to smooth surfaces, and a softer solid is needed on rougher ones. A similar explanation was given by Violano et al. (2021) with a different theory. The comparison is only qualitative, since adhesives are viscoelastic and Dahlquist's modulus refers to a contact time of about one second.

The effective adhesion also determines the pull-off of a sphere of radius $R$ from the rough surface, which has the JKR value $\tfrac32\pi R\,\geff$ if the contact radius is much larger than $\lambda_L$. As the radius decreases with $\geff$, the condition fails close to the loss of stickiness, and pull-off tests with small spheres do not measure $\geff$ there. For a flat punch the maximum mean traction is $\sigma_{\rm po}$. It decreases faster than $\geff^{1/2}$ (Fig.~\ref{f4}b), so it is the first sign of adhesion to be lost.

\section{Conclusions}
The multiscale equation of Joe and co-workers for rough contact is Burgers' equation, once the elastic displacement at the current scale is added to the gap and the elastic compliance is used as time. Elastic instabilities are shocks, and the theory applies to any range of adhesion. For $H=1/2$ the traction law, the contact area, the effective work of adhesion and the pull-off traction have closed expressions, with and without adhesion. For other spectra the solution is a sequence of Gaussian integrals, and general bounds are available.

The effective adhesion of any theory of equilibrium is bounded from below by $\Dg-\Uel$. Persson's theory of 2002 violates the bound near its threshold. Within the present theory there is no sharp threshold. Adhesion becomes negligible in a crossover centred near $\Uel=\Dg$, and the contact area vanishes with it, apart from a logarithmic factor.

The criterion of Persson and Tosatti and that of BAM give the right order of the crossover for $H>1/2$, and Dahlquist's modulus is consistent with it for surfaces of ordinary roughness. The criterion of Pastewka and Robbins is broadly consistent with the theory in the range of their simulations and departs from it for wider spectra with $H>1/2$.

\section*{Data availability}
The codes and data are available from the author.
\section*{Declaration of generative AI in the preparation of this work}
During the preparation of this work the author used Claude (Anthropic) to assist with the mathematical derivations, the numerical codes and simulations, the figures and the text. The author reviewed and revised the results and the text, and is solely responsible for the content of the article.

\appendix
\section{Derivation of Eqs.~(\ref{Bu}) and (\ref{A})}\label{app:B}
From $a=2/(\Es q)$, $da=-2\,dq/(\Es q^2)$, and Eq.~(\ref{JB}) becomes
\begin{equation}
\frac{\p\bar\sigma}{\p a}\Big|_g=\frac{\nu\,\bar\sigma_{gg}}{(1+a\bar\sigma_g)^2},\qquad \nu=\pi qC\,\frac{\Es q^2}{2}.\label{a1}
\end{equation}
Differentiating $\bar\sigma(g,a)=\Sigma(y,a)$, $y=g+a\bar\sigma$, with respect to $g$ gives $\bar\sigma_g=\Sigma_y(1+a\bar\sigma_g)$, hence $1+a\bar\sigma_g=1/(1-a\Sigma_y)$. A second derivative gives $\bar\sigma_{gg}=\Sigma_{yy}/(1-a\Sigma_y)^3$. The right-hand side of Eq.~(\ref{a1}) is therefore $\nu\Sigma_{yy}/(1-a\Sigma_y)$. The derivative with respect to $a$ at fixed $g$ is
\begin{equation*}
\bar\sigma_a=\Sigma_a+\Sigma_y(\bar\sigma+a\bar\sigma_a)\quad\Rightarrow\quad(1-a\Sigma_y)\,\bar\sigma_a=\Sigma_a+\Sigma\Sigma_y .
\end{equation*}
Equating the two expressions gives Eq.~(\ref{Bu}).

A property $f$ averaged with the same Gaussian kernels obeys $f_a=\nu f_{gg}/(1+a\bar\sigma_g)^2$ at fixed $g$. With $f(g,a)=A(y,a)$ and $y_g=1+a\bar\sigma_g$, $f_{gg}/y_g^2=A_{yy}+A_y\,a\bar\sigma_{gg}/y_g^2$, so $f_a=\nu A_{yy}+aA_y\bar\sigma_a$. Also $f_a=A_a+A_y(\bar\sigma+a\bar\sigma_a)$. The difference is Eq.~(\ref{A}). For constant $\nu$ its solution is the average of the initial value with the weight in Eq.~(\ref{CH}), which gives $A=Z_c/Z$.

\section{Proofs for Section~\ref{sec:gen}}\label{app:P}
We first need an estimate of the slope. Let $w=\Sigma_y$. From Eq.~(\ref{Bu}), $w_a+\Sigma w_y+w^2=\nu w_{yy}$. At a maximum of $w$ the diffusive term is not positive, so $dw_{\max}/da\le-w_{\max}^2$. For the solution that starts at $a=0$, where $w$ can be arbitrarily large, $w\le1/a$.

To prove the energy bound (\ref{bound}), note that at $y_*$, the minimum of $\Phi$, $\Phi_y=0$ and Eq.~(\ref{HJ}) gives $d\geff/da=-\nu\Phi_{yy}(y_*)\ge-\nu/a$, by the slope estimate. At $a_1$, Eq.~(\ref{HL}) with $y=g_0$ gives $\geff=\Dg$. Integrating, $\geff\ge\Dg-\int(\nu/a)\,da$, and $(\nu/a)\,da$ is $\frac\pi2\Es q^2C\,dq$ in absolute value.

To prove that $\geff>0$, note that since $\Phi_y^2\ge0$, Eq.~(\ref{HJ}) gives $\Phi_a\le\nu\Phi_{yy}$. By the comparison principle $\Phi(y,a_L)$ is not larger than the solution of the heat equation with the same initial value,
\begin{equation*}
\Phi(y,a_L)\le\frac{1}{h\sqrt{2\pi}}\int\Phi(y',a_1)\,e^{-(y-y')^2/2h^2}dy' .
\end{equation*}
With Eq.~(\ref{ZR}), $\Phi(y',a_1)$ is zero for $y'>y_0$, negative for $|y'|<y_0$ and positive for $y'<-y_0$. The kernel contains the factor $e^{yy'/h^2}$. For $y$ large and positive the interval just below $y_0$ prevails over the region $y'<-y_0$, by a factor that grows as $e^{2yy_0/h^2}$ apart from powers of $y$. The integral is then negative, so $\min\Phi<0$ and $\geff>0$.

To prove the pull-off bound (\ref{po}), let $\Sigma$ reach its maximum $\sigma_{\rm po}$ at $y_p>y_*$. By the slope estimate, $\Sigma\ge\sigma_{\rm po}-(y_p-y)/a_L$ for $y<y_p$, which is positive over a length $a_L\sigma_{\rm po}$. As $\Sigma(y_*)=0$, this length lies inside $(y_*,y_p)$. If $\Sigma\ge0$ beyond $y_p$, as for an attractive tail,
\begin{equation*}
\geff=\int_{y_*}^\infty\Sigma\,dy\ \ge\ \tfrac12a_L\sigma_{\rm po}^2=\frac{\sigma_{\rm po}^2}{\Es q_L}.
\end{equation*}

\section{Numerical methods}\label{app:N}
To solve Burgers' equation for a general spectrum, the range of $a$ was divided into 160 intervals with constant $\nu$, and Eq.~(\ref{CH}) was applied in each. This is exact for a piecewise-constant viscosity. The method takes about one second for each case. At high load without adhesion the parabola of full contact, $y^2/(2a)$, is taken out of the potential before averaging, which is exact and avoids the loss of accuracy near full contact. In seven cases where Eq.~(\ref{JB}) can be solved directly by finite differences, the two values of $\geff$ differ by less than $4\times10^{-4}\Dg$ and those of the maximum traction by 0.1\%. For $H=1/2$ the method and the closed formula agree within $10^{-5}\Dg$ at $q_1/q_L=16$.

In the simulations the energy per unit area is
\begin{equation*}
W=\sum_{\mathbf q}\frac{\Es q}{4}|u_{\mathbf q}|^2+\langle U_0(\bar g+h(\mathbf x)+u(\mathbf x))\rangle .
\end{equation*}
It was minimised over $u$ and $\bar g$ by a quasi-Newton method with Fourier preconditioning, on grids of $512^2$ to $1024^2$ points. The cell contained four of the longest waves per side, or two for $\kL=0.05$ and part of $\kL=0.1$. Refining the grid on the same surface changed $\geff$ by less than 0.05\%. Starting from full contact or from separated surfaces changed the energy by at most $0.002\,\Dg$ in the cases tested.

\section*{References}
\begin{small}\setlength{\parindent}{-1.5em}\setlength{\leftskip}{1.5em}\setlength{\parskip}{2pt}

Bush, A.W., Gibson, R.D., Thomas, T.R., 1975. The elastic contact of a rough surface. Wear 35, 87--111.

Ciavarella, M., 2017. On Pastewka and Robbins' criterion for macroscopic adhesion of rough surfaces. J. Tribol. 139, 031404.

Ciavarella, M., 2018. A very simple estimate of adhesion of hard solids with rough surfaces based on a bearing area model. Meccanica 53, 241--250.

Ciavarella, M., 2020. Universal features in ``stickiness'' criteria for soft adhesion with rough surfaces. Tribol. Int. 146, 106031.

Ciavarella, M., Papangelo, A., 2018. A modified form of Pastewka--Robbins criterion for adhesion. J. Adhes. 94, 155--165.

Cole, J.D., 1951. On a quasi-linear parabolic equation occurring in aerodynamics. Q. Appl. Math. 9, 225--236.

Dahlquist, C.A., 1969. Pressure-sensitive adhesives. In: Patrick, R.L. (Ed.), Treatise on Adhesion and Adhesives, vol. 2. Dekker, New York, p. 219.

Dalvi, S., Gujrati, A., Khanal, S.R., Pastewka, L., Dhinojwala, A., Jacobs, T.D.B., 2019. Linking energy loss in soft adhesion to surface roughness. Proc. Natl. Acad. Sci. USA 116, 25484--25490.

Fuller, K.N.G., Tabor, D., 1975. The effect of surface roughness on the adhesion of elastic solids. Proc. R. Soc. Lond. A 345, 327--342.

Hopf, E., 1950. The partial differential equation $u_t+uu_x=\mu u_{xx}$. Commun. Pure Appl. Math. 3, 201--230.

Joe, J., 2026. Kolmogorov theory of rough surface contact. Phys. Rev. E 114, 065502.

Joe, J., Scaraggi, M., Barber, J.R., 2017. Effect of fine-scale roughness on the tractions between contacting bodies. Tribol. Int. 111, 52--56.

Joe, J., Thouless, M.D., Barber, J.R., 2018. Effect of roughness on the adhesive tractions between contacting bodies. J. Mech. Phys. Solids 118, 365--373.

Joe, J., Wang, A., Barber, J.R., 2023. Load--displacement relation and gap distribution between rough surfaces: partial differential equations approach. J. Mech. Phys. Solids 180, 105397.

M\"user, M.H., Dapp, W.B., Bugnicourt, R., et al., 2017. Meeting the contact-mechanics challenge. Tribol. Lett. 65, 118.

Pastewka, L., Robbins, M.O., 2014. Contact between rough surfaces and a criterion for macroscopic adhesion. Proc. Natl. Acad. Sci. USA 111, 3298--3303.

Persson, B.N.J., 2001. Theory of rubber friction and contact mechanics. J. Chem. Phys. 115, 3840--3861.

Persson, B.N.J., 2002. Adhesion between an elastic body and a randomly rough hard surface. Eur. Phys. J. E 8, 385--401.

Persson, B.N.J., Scaraggi, M., 2014. Theory of adhesion: role of surface roughness. J. Chem. Phys. 141, 124701.

Persson, B.N.J., Tosatti, E., 2001. The effect of surface roughness on the adhesion of elastic solids. J. Chem. Phys. 115, 5597--5610.

Violano, G., Afferrante, L., Papangelo, A., Ciavarella, M., 2021. On stickiness of multiscale randomly rough surfaces. J. Adhes. 97, 509--527.
\end{small}
\end{document}